\DeclareUnicodeCharacter{0328}{}

\documentclass[%
 reprint,
 amsmath,amssymb,
 aps,
]{revtex4-2}

\usepackage{dcolumn}
\usepackage{bm}

\usepackage{graphicx}
\usepackage{caption}
\usepackage{subcaption}
\usepackage{graphicx,hyperref}
\expandafter\let\csname equation*\endcsname\relax
\expandafter\let\csname endequation*\endcsname\relax
\usepackage{amsmath}
\usepackage{amssymb}
\usepackage{multirow, makecell, comment} 
\newcommand{\fla}[1]{\begin{flalign}#1\end{flalign}}
\usepackage{braket}
\usepackage{lineno}
\usepackage{lipsum}
\usepackage{xcolor}
\usepackage{soul}
\usepackage{array}

\begin{document}

\preprint{APS/123-QED}
\preprint{APS/123-QED}
\title{Macroscopic cavity QED near graphene interface : 
Heisenberg equation's description vs dyadic Green's function approach.}


\author{Ali.A. Kamli$^1$}
\author{Jabir W. Hakami$^2$}
\affiliation{$^{1}$ Independent Researcher (Formerly at Jazan University), Jazan Box 114, Saudi Arabia,}
\affiliation{$^{2}$ Department of Physical Sciences, Physics Division, Jazan University, Jazan Box 114, Saudi Arabia.
\\
 E-mails: 
 aamk0083@gmail.com,
 j.hakami@jazanu.edu.sa}

\begin{abstract}

We investigate the correspondence between the Heisenberg equation's description with phenomenological quantization of low attenuation fields, and the dyadic Green's function approach to some quantum electrodynamic aspects namely radiative decay rate and Lamb shift. We apply the two formalisms to the case of radiative decay rate and Lamb shift of a two level emitter coupled to low attenuation surface plasmon modes of a single graphene sheet. We show the two methods are in excellent agreement in the calculations of decay rates, and "good" agreement within $10\%$ discrepancy in the Lamb shift calculations. We explore the behavior of decay rate and Lamb shift in the two schemes at very short distances from interface. The analysis reveals that in the Heisenberg equation description the radiative decay rates decrease exponentially with increasing distance z between the the emitter and graphene interface, while in the Greens function approach they show $\frac{1}{z^3}$ dependence. The Lamb shift calculations show oscillatory behavior at very short distances in the Green's function approach.   
\end{abstract}

\maketitle

\date{\today}

\section{Introduction}

Macroscopic quantum electrodynamics concerns light matter interactions in material media with interfaces and boundaries. The processes of spontaneous emission and Lamb shift are two most fundamental problems in quantum electrodynamics. Spontaneous emission occurs when an excited atom drops to a ground state emitting quantum radiation accompanied by frequency shift in the atomic energy levels known as Lamb shift first observed by Lamb and Retherford \cite{Lamb1947} and analyzed by Bethe \cite{Bethe1947} and Welton \cite{Welton1948}. The interaction dynamics of these two processes are governed by Heisenberg equation of motions for the field and atomic operators or by the master equation for the density operator \cite{Eberly1975,Milonni94,Berman1994,Scully1997}. Because the expectation values of the Heisenberg equation operators are equal to the density matrices in the master equation, these two approaches (Heisenberg equation of motion and master equation) are equivalent. The origin and interpretation of these two QED processes has been the subject of long debate over the years ( see \cite{Eberly1975,Milonni94}, and references therein). On one hand they are attributed to the vacuum fluctuation effects. On the other hand they are interpreted as induced by a radiation reaction emitter source field. The first view point emerges when the operators products that inter the mathematical formulations of Heisenberg equations are put in the normal ordering form while the second picture results when operators symmetric  ordering is adopted. All options of normal ordering, anti normal ordering, and symmetric ordering of operators are widely accepted as correct and lead to exactly the same results, whereas their interpretations are completely different.  The importance of these two and other QED processes is not confined to theoretical or academic level, but extend to practical and device applications in modern plasmonics and photonics where radiative decay rate and Lamb shift have been studied in various material media \cite{Fleischhauer2011,Chang2017,Eriksen2022,Liao2024,Eriksen2025,Verlekar2025}. The field of macroscopic cavity QED research has been facilitated by the pioneering work of Purcell who showed in a seminal paper \cite{Purcell1946} that spontaneous emission (and later research on Lamb shift) is not an intrinsic property of the dipole emitter, and may be influenced by the environment that surrounds the emitter. 
The QED calculations for the spontaneous emission and Lamb shift demand full quantum theory where both atoms and fields are quantized. We restrict our attention in this work to non-relativistic case. In macroscopic media the field quantization is achieved using dyadic Green's function theory through fluctuation-dissipation theorem where the field correlations are related to the imaginary part of dyadic Green's function.  This approach has been successful and widely used in many cavity QED calculations  \cite{Welsch96,Matloob1995,Huttner92,Dung1998}. On the other hand, field quantization may be achieved phenomenologically by converting the field amplitude into field operators and demanding that the quantized field energy is equal to the total energy in dispersive but otherwise lossless or low loss medium. This field quantization is valid in media with low losses and has been also used by many authors \cite{Loudon2003,Tame2013,Ferreira2020,Kamli2025}. Since graphene plasmonics promise to display low losses, this particular method of quantization seems suitable for QED calculations in graphene structures and other media with low losses. 
The dyadic Green's function approach is known to be robust and takes into account the material fluctuations and dissipation. It is also known to involve heavy analytical calculations and require large computational resources and time. The Heisenberg equation description with phenomenological field quantization relies on the assumption of low attenuation, and has the advantage of more convenient and less demanding numerical simulation.   

In this work we undertake analytical and numerical calculations and provide detailed calculations of both quantization schemes and compare, within the Heisenberg equation of motion, the spontaneous emission and Lamb shift calculations in low attenuation case using phenomenological field quantization and the Green's function field quantization and highlight the conditions when the two methods agree and discuss the success or limitations of this proposal. In particular we take the case of single graphene sheet  plasmonic environment, a subject that has flourished recently in particular with the advent of graphene with its exceptional properties, which has become an arena for testing and exploring many QED problems with possible control of physical outcomes and tailor the results for practical applications. We consider radiative spontaneous emission and Lamb shift due to a two level emitter coupled to graphene surface plasmon polariton modes in proximity of a 2D graphene thin sheet of conductivity $\sigma$ immersed between two much thicker semi-infinite media of dielectric media. Surface plasmon polaritons (SPs) are the electromagnetic modes of the dressed light-matter coupling that takes place at the interface of metal like material media and couple strongly to dipole emitters \cite{Barnes03,Zayats05,Maier07,Tame2013}. These SPs have long enjoyed interesting optical properties that made them the focus of intense research. An important property of SPs is their ability to confine light into nanosclae regions of space due to the highly confined nature of the fields near interfaces. The SPs field confinement has always been associated with energy losses in media, and besides tunability this has been a major obstacle in plasmonics  \cite{Kamli08,Moiseev10,Ozbay06,Gram2010}. 
Recently graphene has been suggested as a new platform for plasmonics \cite{Geim2011,Novoselov2011,Novoselov2005,Falkovsky2008,Koppens2011,Abajo2014,Goncalves2016}. 
Graphene plasmonics are more tunable due to graphene chemical doping or electric gating, with its conductivity can be varied with many parameters like Fermi energy, temperature, field mode, and electron density so that graphene surface plasmons (GSP) can be well tuned to desired frequency using such varied parameters  \cite{Maier07,Goncalves2016,Novotny2012}. The strong coupling of GSPs to light results in huge optical enhancements which means that due to their strong interaction with light, the resultant SP field near interface has larger intensities than the exciting fields,
which have already opened up exciting possibilities for applications in the field of surface enhanced Raman scattering (SERS) \cite{Ru2008}.
Furtheremore GSPs enjoy low losses below the Fermi energy which means they have longer propagation distance, which can be 10 and more $\mu$m, that opens up unique opportunities for the realization of coherent strong interaction of plasmons with atoms \cite{Koppens2011,Goncalves2016}.

 Our main goal is to explore radiative decay rate and Lamb shift (within non-relativistic regime) in the two schemes namely phenomological field quantization and Green's function quantization within the frame work of Heisenberg equation of motion, and provide comparative analysis of the two schemes. We further study their modifications due to coupling of dipole emitter to SP fields near a graphene sheet. We first introduce the phenomenological quantization of the radiation field appropriate for the graphene sheet modes and use it to derive spontaneous emission and Lamb shift from Heisenberg equation of motion (scheme-H). Then we use the Green's function dydaic approach (scheme-G) which has received much interest recently to calculate spontaneous emission and lamb shift due to dipole source field. We explore the two schemes and discuss the success and limitations of this approach. 

\begin{figure}   
\centering
    {\includegraphics[width=8cm]{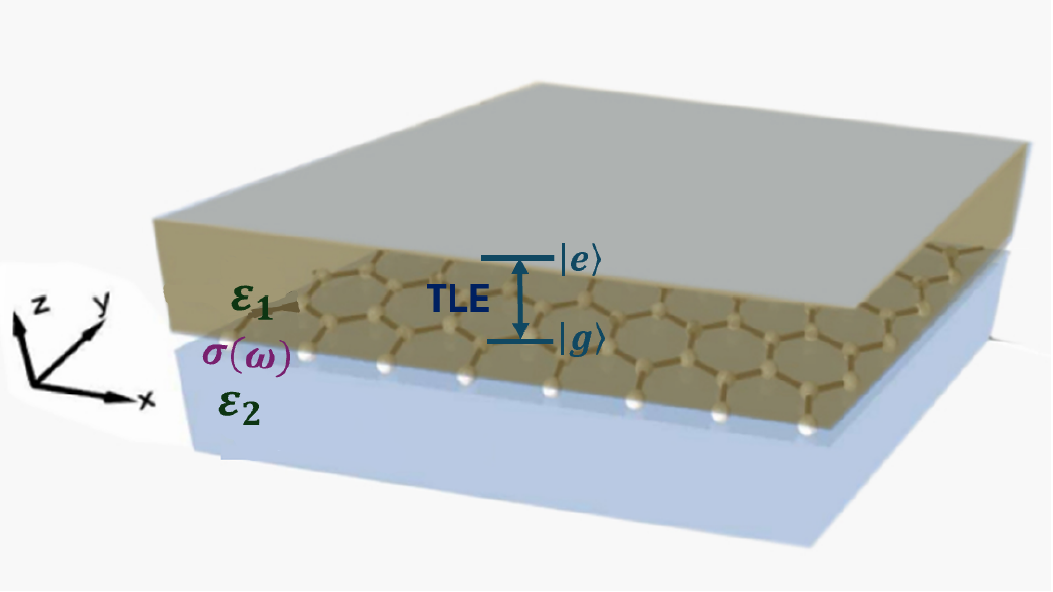} }
    \caption{2D single graphene sheet of conductivity $\sigma(\omega)$ between two semi-infinite half spaces with constant dielectric functions $\varepsilon_1$ and $\varepsilon_2$. A two level emitter of excited $|e>=|2>$ and ground $|g>=|1>$ states  can be placed above or below the graphene sheet. }
    \label{fig:fig1}
\end{figure}

\section{Graphene plasmonics modes}

Figure 1 shows the simplest system of graphene based
plasmonics consisting of a 2D thin layer of graphene
of surface conductivity $\sigma(\omega)$ sandwiched between two much
thicker dielectric layers. The two dielectrics are taken to
have constant real dielectric functions $\varepsilon_1$ and $\varepsilon_2$. We take propagation along in-plane unit vector $\hat{u}_{||}$ ,
so that ($\hat{u}_{||}-\hat{z}$) is the plane of incidence where z is normal
to interface. To keep the discussion general, we consider
a light field $E_{in}$ incident in upper medium with amplitude
$A_0$ and wave vector $\boldsymbol{k}^{'}_{1} = K_{||}\hat{u}_{||}-k_{z1}\hat{z}$, and impinges on the graphene sheet at the interface where it is partially
scattered (or reflected) into field $E_{sc}$ with amplitude $A_1$ and wave vector $\boldsymbol{k}_{1} = K_{||}\hat{u}_{||}+k_{z1}\hat{z}$ and partially transmitted
(or refracted) $E_{tr}$ with amplitude $A_2$ and wave
vector $\boldsymbol{k}_{2} = K_{||}\hat{u}_{||}-k_{z2}\hat{z}$.
The complex wave numbers parallel and normal to interface $K_{||} = k_{||} + i\kappa$ and $k_{zj}$ are related as $k_{zj} = (\varepsilon_j k^{2}_0-K^{2}_{||})^{1/2}$ , $k_0 = \omega/c$ for j=1,2.
The graphene structure in Fig.1 supports both transverse
magnetic (TM) or p-polarized waves, and transverse electric
(TE) or s-polarized electromagnetic modes. For TM polarized
modes the fields satisfy Maxwell wave equations
and have the general forms

 \fla{
{\textbf{E}_{in}}(\textbf{r},k_{||})=& A_0 (\hat{\textbf{u}}_{||}+\hat{\textbf{z}}\frac{K_{||}}{k_{z1}}) e^{iK_{||}.r_{||}-ik_{z1} z}
\nonumber \\
{\textbf{E}_{sc}}(\textbf{r},k_{||})=& A_1 (\hat{\textbf{u}}_{||}-\hat{\textbf{z}}\frac{K_{||}}{k_{z1}}) e^{iK_{||}.r_{||}+ik_{z1} z}
\nonumber \\
{\textbf{E}_{tr}}(\textbf{r},k_{||})=& A_2 (\hat{\textbf{u}}_{||}+\hat{\textbf{z}}\frac{K_{||}}{k_{z2}}) e^{iK_{||}.r_{||}-ik_{z2} z}
\label{Fields-1}
}

The TE polarized SP modes electric fields can be written in a similar form.
We see that the wave number components
$k_{zj}$ are in general complex and depending on the frequency $\omega$ there are
three types of waves; propagating waves in medium 1,
propagating waves in medium 2, and surface waves that
propagate along the interface with field amplitudes decaying
into both sides of the interface. We are interested
in the interface surface plasmon waves which we discuss
below. The magnetic fields associated with these electric fields are calculated from the relation $i\mu_0\omega\textbf{H}=\bigtriangledown\times\textbf{E}$, where $\mu_0$ is vacuum permeability. 
The constants $A$ are to be determined from interface boundary conditions and SP field quantization shortly.  
The presence of the graphene two-dimensional charge sheet at the  interface presents jump conditions on the tangential component of the magnetic fields in addition to the continuity of the tangential component of the electric field.  These two conditions on continuity of the tangential components of the electric fields and jump condition on tangential components of the magnetic fields at z=0 lead to

\fla{
&\textbf{E}_1^{||}=\textbf{E}_2^{||} ,
\nonumber
 }
\fla{
&\hat{z}\times[\textbf{H}_{1}-\textbf{H}_{2}]=\sigma\textbf{E}_1^{||} ,
}
\noindent
where $\sigma=\sigma(\omega)$  is the frequency dependent graphene two dimensional surface conductivity, given below. Applications of these boundary
conditions at z=0 leads to reflection $r^{s,p}=A_1/A_0$ and transmission $t^{s,p}=A_2/A_0$
Fresnel coefficients for the single graphene interface system for the s-polarized and p-polarized waves 

\fla{
r^s=\frac{k_{z1}-k_{z2}-\mu_0 \omega\sigma(\omega)}{{k_{z1}+k_{z2}+\mu_0 \omega\sigma(\omega)}},
\nonumber
\\
r^p=\frac{k_{z2}\varepsilon_1-k_{z1}\varepsilon_2-k_{z1} k_{z2} \sigma(\omega)/(\varepsilon_0 \omega)}{k_{z2}\varepsilon_1+k_{z1}\varepsilon_2+k_{z1} k_{z2} \sigma(\omega)/(\varepsilon_0 \omega)},
\label{Fresnel Reflection}
}
 and
 \fla{
t^s=\frac{2k_{z1}}{{k_{z1}+k_{z2}+\mu_0 \omega\sigma(\omega)}},
\nonumber
\\
t^p=\frac{2k_{z2}\varepsilon_1}{k_{z2}\varepsilon_1+k_{z1}\varepsilon_2+k_{z1} k_{z2} \sigma(\omega)/(\varepsilon_0 \omega)},
\label{Fresnel Transmission}
}

These are Fresnel coefficients for all types of modes in the structure, but we shall focus only on surface plasmon modes supported by graphene sheet. Surface plasmon modes are solutions to homogeneous Maxwell wave equations with no incident external field,  i.e. $A_0=0$ and characterized by field amplitudes that decay away from both sides of interface. They correspond to pole resonance in Eqs.\eqref{Fresnel Reflection},\eqref{Fresnel Transmission}. Setting the poles equal to zero in these equations and making the identification $k_{zj}=i\beta_j$ for decaying modes, we obtain the conditions for the existence of surface plasmon modes with s-polarization  
\fla{
\beta_1+\beta_2-i\mu_0 \omega\sigma(\omega)=0,
\label{s-dispersion}
}
\noindent
and p-polarization
\fla{
\frac{\varepsilon_1}{\beta_1}+\frac{\varepsilon_2}{\beta_2}+i\frac{\sigma(\omega)}{\varepsilon_0 \omega}=0.
\label{p-dispersion}
}
\noindent where we now have $\beta_j =\text{Re} [K^{2}_{||}-\varepsilon_j (\omega/c)^{2}]^{1/2}$.

 We see from the above equations, that the effect of the 2D graphene sheet is quantified by its surface conductivity, which for the graphene sheet of interest here is given by the expressions \cite{Falkovsky2008,Koppens2011,Goncalves2016}:
\fla{
\sigma(\omega)=\frac{e^2}{4\pi\hbar} \textit{f}(\omega),
\nonumber
\\
\textit{f}(\omega) =  
\frac{8i K_{B}T}{\hbar(\omega+i\tau^{-1})} \ln \left(2\text{cosh}[\frac{E_F}{2K_{B}T}]\right)+
\nonumber
\\
[\frac{\pi}{2}+\text{arctan}(\frac{\hbar\omega-2E_F}{2K_{B}T})
\nonumber
\\
-\frac{i}{2}\ln\frac{(\hbar\omega+2E_F)^2}{(\hbar\omega-2E_F)^2+(2K_{B}T)^2}].
\label{conductivity}}

The first term in this equation is the intra band contribution to conductivity coming from the electron transitions within the same band, and the remaining terms are the interband part from processes that involve electron transitions across the bands \cite{Goncalves2016}. The graphene conductivity is frequency-dependent $\omega$. It also depends on temperature $T$, Fermi energy $E_F$, and electron scattering rate $1/\tau$, but for notational convenience we only display frequency dependence in the function $f(\omega)$.  $K_B$ and $\hbar$ are the Boltzmann and Planck constants, $e$ is the electronic charge and $\omega$ is the excitation frequency. The electron scattering rate $\tau^{-1}$ is usually in the range $\tau\approx 0.1-1$ ps \cite{Koppens2011,Abajo2014}. Throughout this paper we shall assume room temperature $K_B T=0.04$ eV.

The above general dispersion relations \eqref{s-dispersion} and \eqref{p-dispersion} simplify considerably in the special symmetric structure case where $\varepsilon_1=\varepsilon_2$, and reduce to 
\fla{
K_{||p,s}(\omega)=\frac{\omega}{c} n_{p,s}(\omega)
\label{sp-dispersion}
}
 where the complex effective refractive indices $n_{p,s}(\omega)$ for the p and s modes are  given as

\fla{
\textit{n}_p (\omega)=\sqrt{\varepsilon_1-\left( \frac{2\varepsilon_1}{\alpha f(\omega)}\right)^2 },
\textit{n}_s (\omega)=\sqrt{\varepsilon_1-\left(\frac{\alpha f(\omega)}{2}\right)^2}.
\label{indices}
}

\begin{figure}
    \centering
    \subfloat{(a){\includegraphics[width=8cm]{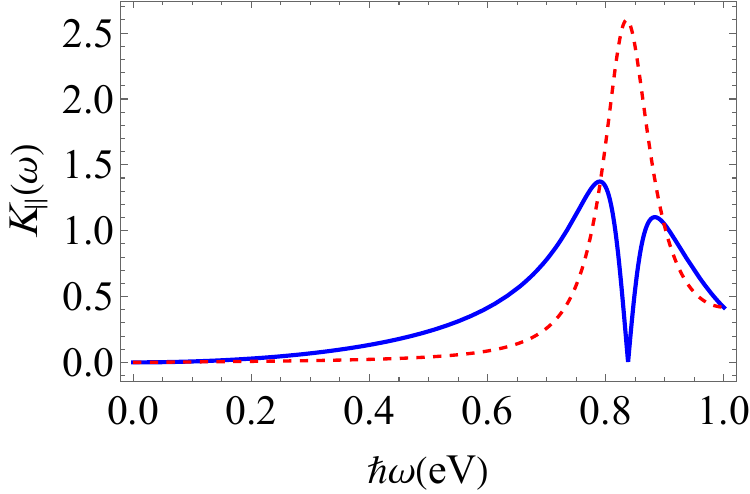}}}
    \qquad
    \subfloat{(b){\includegraphics[width=8cm]{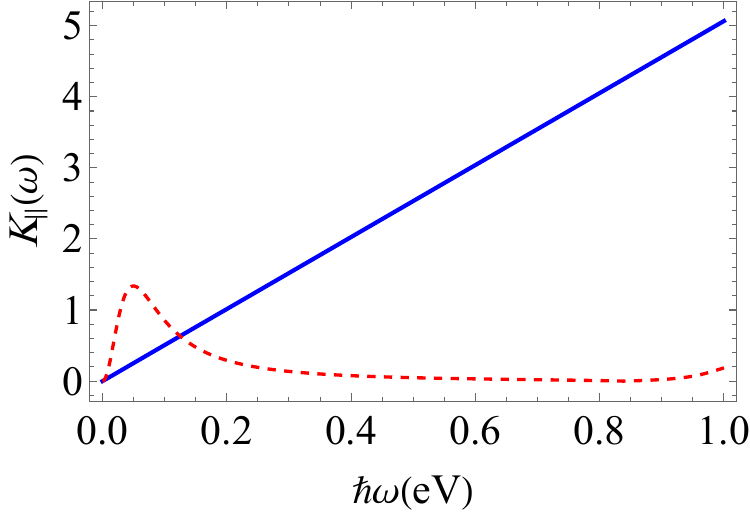}}}
    \caption{ Real (blue solid line) and imaginary (red dashed) parts of complex wave numbers shown as functions of SP excitation frequency $\omega$. (a) TM modes with wave number magnitudes $k_{||}(\omega)$ and $\kappa(\omega)$ in $(\text{nm}^{-1})$,  while (b) TE modes with real part magnitude $k_{||}(\omega)$ in ($\mu \text{m}^{-1}$ ) and imaginary part magnitude $\kappa(\omega)$ in $(\text{mm}^{-1})$. Parameters are $\varepsilon_1=\varepsilon_2=1$, $E_F=0.5$ eV, $\hbar\tau^{-1}=0.05$ eV}
    \label{fig:dispersion}
\end{figure}

The dispersions given by Eqs.\eqref{sp-dispersion} and Eq.\eqref{indices} are shown in Fig.\ref{fig:dispersion} for the symmetric structure $\varepsilon_1=\varepsilon_2=1$,  where we show the SP  real $k_{||}$ and imaginary $\kappa$ parts of complex wave number $K_{||}$ as functions of the excitation frequency $\omega$ for both TM (a) and TE modes (b) with graphene conductivity as in Eq.\eqref{conductivity} and Fermi energy $E_F=0.5$ eV. The wave number shows nonlinear dependence on frequency. To understand this behavior, we consider the dispersion of the TM mode which from Eq.\eqref{indices} is  $K_{||}(\omega)=\omega/c \sqrt{1-(2/\alpha f(\omega))^2}$, where
$\alpha=\frac{e^2}{4\pi\varepsilon_0c\hbar}=\frac{1}{137}$, is the atomic fine structure constant, and the function $\textit{f}(\omega)$ is defined in Eq.\eqref{conductivity}. The wave number starts from zero for low frequency and increases and then suffers a dip when the quantity under the square root is zero which for the chosen parameters occurs at $\hbar\omega=0.837$ eV for $E_F=0.5$ eV. Then it increases again and drops again near Fermi energy. 
Here we point out a number of observations. 
From Fig.\ref{fig:dispersion} we note the wide range of tunability in the operating mode energy $\hbar\omega$ available below $2E_F$, with low losses. 
In this frequency range, the magnitude of the TM real part of wave number is $k_{||}=\text{Re}(K_{||})=10^8-10^9$/m, which is 1-2 orders of magnitude larger than the free space wave number $(=10^7)$/m \cite{Koppens2011,Abajo2014,Goncalves2016}. This feature of large wave number is interesting for strong  coupling of SP modes with emitters in the graphene environment. Furthermore the imaginary part $\kappa=\text{Im}(K_{||})$ is very small compared to real part, so SP graphene losses can be ignored below Fermi energy at sufficiently small plasmon propagation distances, a feature that we shall discuss further in later parts of this work. The wave numbers in Fig.\eqref{fig:dispersion} have magnitudes for TM modes (a) $k_{||}(\omega)$ and $\kappa(\omega)$ in the order $(10^9/\text{m})$, while for TE modes (b) $k_{||}(\omega)$ is in the order $(10^6/\text{m})$ and imaginary part $\kappa(\omega)$ of magnitude  $(10^3/\text{m})$. So the magnitude of real wave number in TM case is 2-3 orders of magnitudes larger than the TE case. This indicates that TM modes dominate and this will have important implications later on when we explore atom -field dynamics.

The analysis furthermore shows that for energy below electron scattering rate $\hbar\tau^{-1}$ the imaginary part of the complex wave number is larger or comparable to its real part (see Fig.\eqref{fig:dispersion}b) and thus GSPs losses are significant in this low energy range. We therefore define our operating frequency as the range where losses are very low which spans the range $\hbar\tau^{-1}<\hbar\omega<2E_F$. For the case $E_F=0.5$ eV and $\hbar\tau^{-1}=0.05$ eV, this frequency range is about $0.2-0.8$ eV and increases for larger $E_F$. 

\section{Graphene SP field quantization}
The SP fields are solutions to homogeneous wave equation with no external source field, and the SP fields are excited using special techniques to satisfy the conservations of energy and momentum. These field modes are in their lowest energy and may be regarded as the "graphene vacuum field" similar to free space case. This graphene vacuum field will induce an excited emitter nearby to spontaneously discharge its energy in the same way the usual vacuum field causes spontaneous emission and Lamb shift in standard quantum electrodynamics in free space. To calculate the rate of spontaneous emission of excited two level emitter and Lamb shift near the graphene system, the fields have to be quantized in terms of field operators by demanding that the quantized energy of the SP field modes is equal to the electromagnetic energy in the dispersive but otherwise nearly lossless graphene structure. This process determines the field amplitude which quantifies the emitter-SP field coupling strength. This phenomenological quantization approach is valid in the frequency range where medium losses can be ignored.       

Graphene SP modes are localized interface eigenmodes that propagate parallel to interface in the $\hat{u}_{||}$ direction and decay away with increasing distance from interfaces at z=0. We saw in Fig.\ref{fig:dispersion} that graphene SP losses are very low $K_{||}\approx k_{||}$ for the frequency range $\hbar\tau^{-1}<\hbar\omega<2E_F$, then in this frequency range losses can be neglected, and the transverse 2D SP fields that satisfy the Maxwell equations are constructed from the 2D Fourier components of SP modes given in Eq.\eqref{Fields-1}in the form  
\fla{
\textbf{E}(\textbf{r},t)=& \frac{\mathcal{S}}{4\pi^2}
\sum_{\lambda}\int d^2k_{||} \textbf{E}_{\lambda}(z,k_{||})  e^{i(k_{||}.r_{||}-\omega t)}+H.C.,
\label{E-field}
}

\noindent
where $\mathcal{S}$ is quantization area, $\lambda=p(s)$ refers to TM(TE) polarized  SP modes. The mode frequency $\omega$ and real wave number $k_{||}(\omega)$ are related by the dispersion relation Eqs.\eqref{sp-dispersion} and \eqref{indices}. The localized SP field amplitudes $\textbf{E}_\lambda(z,k_{||})=A_\lambda(k_{||})\textbf{F}_\lambda(z,k_{||})$, and the classical mode structure functions $\textbf{F}_\lambda(z,k_{||})$ that satisfy wave equations and the boundary conditions, are given in the two half spaces, for p and s modes respectively, 
\fla{
{\textbf{F}_{p}}(z,k_{||})=&\text{u(z)} 
(\hat{\textbf{u}}_{||}+i\hat{\textbf{z}}\frac{ k_{||}}{\beta_1})e^{-\beta_1 z}+
\nonumber \\
& \text{u(-z)} 
(\hat{\textbf{u}}_{||}-i\hat{\textbf{z}}\frac{k_{||}}{\beta_2})e^{\beta_2 z},
\label{Exp-electric-field}
}     
\fla{
&{\textbf{F}_{s}}(z,k_{||})=(\hat{\textbf{z}}\times\hat{\textbf{u}}_{||})[u(z) e^{-\beta_1 z}+u(-z)e^{\beta_2 z}]. 
\label{field_out}
}
\noindent
where $u(z)$ is the unit step function, and $\beta_j$ are defined in Eqs.\eqref{s-dispersion} and \eqref{p-dispersion}.

The field amplitudes ${A}_{\lambda}$ are determined from the quantization procedure 
\cite{Tame2013,Ferreira2020,Kamli2025} that is established by 
recalling that each field mode is an harmonic oscillator of frequency $\omega$, and assigning the field amplitude $A(k_{||})$ the status of quantum harmonic operator. So we make the identification
\fla{
&{\text{A}}_{\lambda}(k_{||})\rightarrow\mathcal{C}_{\lambda}(k_{||}) \hat{a}_{\lambda}(k_{||},t) ,{\text{A}_{\lambda}^{*}}(k_{||})\rightarrow\mathcal{C}_{\lambda}^{*}(k_{||}) \hat{a}_{\lambda}^{\dagger}(k_{||},t), 
\label{6}
\nonumber
}
where $\hat{a}$ and $\hat{a}^{\dagger}$ are the surface plasmonic bosonic modes annihilation and creation operators that obey the equal time commutation relation
\fla{
&[{\hat{a}_{\lambda}}(k_{||},t),{\hat{a}^{\dagger}_{\lambda^{'}}(k_{||}^{'},t)]=\delta_{\lambda\lambda^{'}} \delta(k_{||}-k_{||}^{'})}.
}
Thus the SP field takes now the quantized operator form
\cite{Tame2013,Loudon2003,Matloob1995,Kamli2025}
 
\fla{
\hat{\textbf{E}}(\textbf{r},t)=& \frac{\mathcal{S}}{4\pi^2}
\sum_{\lambda}\int d^2k_{||} \textbf{E}_{\lambda}(z,k_{||}) \hat{a}_{\lambda}(k_{||},t) e^{ik_{||}.r_{||}}
\nonumber
\\
+H.C.,
\label{quantized-field}
}
\noindent
where $\textbf{E}_\lambda(z,k_{||})=\mathcal{C}_\lambda(k_{||})\textbf{F}_\lambda(z,k_{||})$, and $\mathcal{C}_{\lambda}(k_{||})$ is an overall normalization factor to be determined as follows.  We write the SP field energy operator as sum of quantized harmonic modes as
\fla{
&\hat{H}_F=\frac{1}{2} \int d^2k_{||}\hbar\omega(k_{||}) [\hat{a}_{\lambda}(k_{||})\hat{a}^{\dagger}_{\lambda}(k_{||})+\hat{a}^{\dagger}_{\lambda}(k_{||})\hat{a}_{\lambda}(k_{||})].
\label{Ham-1}
}
On the other hand, the electromagnetic field energy operator in a dispersive but lossless (low losses in the frequency range of interest) dielectric is given by the expression \cite{Novotny2012} 
\fla{
&\hat{H}^{'}_F=\frac{1}{2}\int d^{3}r \left[\tilde{\varepsilon} |\hat{\textbf{E}}(r)|^2+\tilde{\mu}|\hat{\textbf{H}}(r)|^2\right],
\label{Ham-2}
 }
 
 \fla{
 \tilde{\varepsilon}=\text{Re}\left[\frac{\partial}{\partial\omega}\left(\omega\varepsilon_0\varepsilon(\omega)\right)\right] , \tilde{\mu}=\text{Re}\left[\frac{\partial}{\partial\omega}\left(\omega\mu_0\mu(\omega)\right)\right],
 \label{dis}
 }

\noindent
where $\varepsilon(\omega)$  is the medium dielectric function and $\mu(\omega)$  is the magnetic permeability, which are in general position and frequency dependent complex functions, but will be taken constant throughout this work. The magnetic field operator is  calculable from the relation 
$\textbf{H}=\frac{1}{i\mu_0\omega}(\overrightarrow{\bigtriangledown} \times\textbf{E})$. 
Then consistency requires that the two field energy expressions \eqref{Ham-1} and \eqref{Ham-2} are equal. The normalization factor is thus obtained using the SP field operator in Eq.\eqref{quantized-field} and its associated magnetic field into Eq.\eqref{Ham-2} and equating the results with the field energy in Eq.\eqref{Ham-1}. This quantization procedure \cite{Tame2013,Kamli08,Ferreira2020} culminates in the following expression for the normalization factor  

\fla{
\mathcal{C}_{\lambda}(\omega)= \sqrt{\frac{\hbar\omega}{ \varepsilon_0 \mathcal{S} L_{\lambda}(\omega)}}.
\label{Normalization}
}
\noindent
where for the TM polarized SP fields we have,
\fla{L_{p}(\omega)=D_{p}(\omega)+\frac{\omega^2}{c^2}B_{p}(\omega),
\label{LP}
}

\fla{
&\text{D}_{p}(\omega)= \frac{\varepsilon_1}{2\beta_1}\frac{|\beta_1|^2+|k_{||}|^2}{|\beta_1|^2} +
\frac{\varepsilon_2}{2\beta_2}\frac{|\beta_2|^2+|k_{||}|^2}{|\beta_2|^2},
\label{DP}
}

\fla{
&\text{B}_{p}(\omega)=
\frac{1}{2\beta_1} 
\left|\frac{\varepsilon_1}{\beta_1}\right|^2+\frac{1}{2\beta_2} 
\left|\frac{\varepsilon_2}{\beta_2}\right|^2.
\label{SP}
} 
Similarly for TE polarized SP modes we have 

\fla{L_{s}(\omega)=D_{s}(\omega)+\frac{c^2}{\omega^2}B_{s}(\omega),
\label{LS}
}

\fla{
\text{D}_{s}(\omega)=& \frac{\varepsilon_1}{2\beta_1} +\frac{\varepsilon_2}{2\beta_2},
\label{DW}
}
 
\fla{
&\text{B}_{s}(\omega)=\left[ \frac{|\beta_1|^2+|k_{||}|^2}{2\beta_1}+\frac{|\beta_2|^2+|k_{||}|^2}{2\beta_2}\right].
\label{SW}
}

 The quantized field for the SP graphene sheet is given by the final expression \eqref{quantized-field} with a normalization factor \eqref{Normalization} appropriate for the boundary conditions of the graphene sheet. We stress here that this quantization procedure is applicable in the low loss approximation that spans the frequency range $\hbar\tau^{-1}<\hbar\omega<2E_F$ . We shall use this phenomenologically quantized field to explore the dynamics of emitter-SP field coupling, in particular the dipole emitter spontaneous emission and lamb shift in the graphene structure. The time evolution of the field operator $\hat{a}$ and its conjugate is governed by the Heisenberg equation which we consider next.

\section{Heisenberg equation's description}

 The Heisenberg equation of motion of some operator $\hat{O}(t)$ describes the time evolution of this operator \cite{Milonni94,Scully1997,Loudon2003} under the action of the relevant Hamiltonian $\hat{H}$ according to  
 \fla{
 i\hbar\frac{\partial\hat{O}(t)}{\partial t}=[\hat{O}(t),\hat{H}],
 \label{Heisenberg}}
 \fla{\hat{H}=\hat{H}_A+\hat{H}_F+\hat{H}_{int},
\label{H}
}
\fla{\hat{H}_A=&\hbar\omega_0 \sigma^+\sigma^- ,
\\
\hat{H}_F=&\sum_{k\lambda}\hbar\omega_{k\lambda} [\hat{a}^{\dagger}_{k\lambda} \hat{a}_{k\lambda}+\frac{1}{2}],
\\
\hat{H}_{int}=&\sum_{k\lambda} \hbar g_{k\lambda}[\sigma^-(t)+\sigma^+(t)] \hat{a}_{k\lambda}
\nonumber
\\
+&\sum_{k\lambda} \hbar g^{*}_{k\lambda}\hat{a}^{\dagger}_{k\lambda}[\sigma^-(t)+\sigma^+(t)],
}

\noindent
where  $\hat{H}_A$  is the atomic Hamiltonian with transition frequency $\omega_0$ and the two level emitter operators are raising $\sigma^{+}=\ket{2}\bra{1}$, lowering $\sigma^-=\ket{1}\bra{2}$  operators and the inversion $\sigma_{z}=\left(\ket{2}\bra{2}-\ket{1}\bra{1}\right)$,
$\hat{H}_F$  is the SP quantized field part with mode frequency $\omega(k_{||})$, 
and $\hat{H}_{int}=-\hat{d}.\hat{E}(r_0)$  is the dipole interaction Hamiltonian of the SP field with the two level emitter, where the dipole transition operator is $\hat{d}=d(\sigma^-+\sigma^{+})$ with real dipole matrix elements $d=d_{12}=d_{21}$, and the emitter is positioned at $r_0=(r_{||0},z_0>0)$ above interface in the upper medium $z_0>0$, and $\hbar$ is the reduced Planck constant. 
The emitter-SP field coupling strength $g_{k\lambda}(r_0)=-\textbf{d}\cdot \textbf{E}_\lambda(z_0,k_{||})e^{ik_{||}.r_{||0}}/\hbar$ is  a function of position $r_0=(r_{||0},z_0)$, transition frequency $\omega_0$ and other structure parameters. The SP field amplitudes $\textbf{E}_{\lambda}(z,k_{||})$ as in Eq\eqref{quantized-field}. We remark that the Hamiltonian above contains both rotating and non-rotating terms for the correct description of the Lamb shift. 

In the interaction Hamiltonian and other operator product terms, we shall keep the operator products in the normal ordering fashion where annihilation field operator is to the right and creation operator to the left in the operator product. There are also other orderings of the operator product namely anti-normal and symmetric orderings that can be implemented. All these operator product orderings lead to same physical results, but different interpretations \cite{Milonni94}.   

The above quantization specifies the spatial dependence of the SP field, however the time development of the field is contained in the field operator $\hat{a}_\lambda(k_{||},t)$ and its conjugate which are governed by Heisenberg equation of motion Eq.\eqref{Heisenberg} from which we obtain the equations for the SP quantized field operators $\hat{a}_{k\lambda}(t)$ (and its conjugate,  $\hat{a}^{\dagger}_{k\lambda}(t)$ ), 
\fla{
\hat{a}_{k \lambda}(t)=\textit{e}^{-i\omega t} \hat{a}_{k\lambda}(0)
\nonumber
\\
-ig_{k\lambda}^{*} \int_{0}^{t} dt' [\hat{\sigma}^-(t')+\hat{\sigma}^+(t')]e^{i\omega (t'-t)}
\label{a-equation}}
\noindent
Inserting this expression for the annihilation operator into the quantized field \eqref{quantized-field} we obtain the full dipole field in the form $\hat{E}(r,t)=\hat{E}_{F}+\hat{E}_{SF}(r,t) $, where the first term $E_F$ is given by the $\hat{a}_{k\lambda}(0)$ part of the field and accounts for the non-interacting free SP field. The second term $E_{SF}$ which is proportional to the coupling $g_{k\lambda}$ represents the dipole induced part of the field which can be decomposed into positive $E_{SF}^+$ and negative $E_{SF}^-$ frequency parts given respectively in terms of the emitter operators $\sigma^{-}(t) $ and $\sigma^+(t)$ parts, that can be derived from Eq.\eqref{Heisenberg} as,
\fla{
\hat{\sigma}^-(t)=
\textit{e}^{-i\omega_{0} t} \hat{\sigma}^-(0)
\nonumber
\\
+i\sum_{k\lambda} 
\int_{0}^{t} dt' [g_{k\lambda} \hat{\sigma}_{z}(t') \hat{a}_{k \lambda}(t')+g^{*}_{k\lambda} \hat{a}^{\dagger}_{k \lambda}(t')\hat{\sigma}_{z}(t')]
\nonumber
\\
\times e^{i\omega_{0} (t'-t)} 
\label{sigma-equation1}}

Like the field operators in Eq.\eqref{a-equation}, the first term in Eq.\eqref{sigma-equation1} gives the zero order non-interacting parts of the emitter operators, while the terms that are proportional to the coupling $g_{k\lambda}$ are the coupled parts which mix the field and emitter operators. These terms are responsible for the dynamics of the field and emitter operators. We are interested in particular in spontaneous emission rate and Lamb shift which are calculable from the averages of emitter operators as we see.  
The rate of spontaneous emission is defined as the rate of excitation level $d/dt <\sigma^+ \sigma^->$ and Lamb shift is obtained as frequency shift in the emitter levels. From Eq.\eqref{Heisenberg} we have for the operator average $<\sigma^+ \sigma^->$,

\fla{
\frac{d}{dt}<\sigma^+(t)\sigma^-(t)>=
\nonumber
\\
i<\sum _{k\lambda} g_{k\lambda}[\hat{\sigma}^-(t)-\hat{\sigma}^+(t)]\hat{a}_{k\lambda}(t)+
\nonumber
\\
g^{*}_{k\lambda}\hat{a}_{\lambda}^{\dagger}(t)[\hat{\sigma}^-(t)-\hat{\sigma}^+(t)]> 
\label{sigma-sigma-equation}}

Inserting expressions \eqref{a-equation} and \eqref{sigma-equation1} into this equation, and employing Markov approximation, we obtain the following expression valid to order $|g_{k\lambda}|^2$ 
\fla{
\frac{d}{dt}<\sigma^+(t)\sigma^-(t)>=-\Gamma <\sigma^+(t)\sigma^-(t)> 
\label{level-decay}
}
\noindent
where rate of spontaneous emission is given by the expression
 \fla{
\Gamma=& 2 \pi
\sum_{k\lambda} |g_{k\lambda}|^2 \Delta(\omega-\omega_0),
\label{Fermi-rule}
}
which is the usual Fermi golden rule. The dipole emitter field coupling is 
 \fla{
 |g_{k_{||}\lambda}|=\frac{|\textbf{d}.\textbf{E}_{\lambda}(z,k_{||})|}{\hbar}=\frac{|\mathcal{C_{\lambda}}\textbf{d}.\textbf{F}_{\lambda}(z,k_{||})|}{\hbar},
 \label{coupling}
 }
 \noindent
 and the dipole moment vector is given as 
\fla{
\textbf{d}=d[(\hat{x}\text{cos}\phi_d+\hat{y}  \text{sin}\phi_d)\text{sin} \theta_d+\hat{z}\text{cos}\theta_d], 
\label{angles}
}
where $\phi_d$ is the dipole angle with x-axis and $\theta_d$ is the angle with z-axis, and the field is calculated at the dipole position. 

The process of spontaneous emission is accompanied by a shift $\delta\omega$ in the transition frequency $\omega_0$ that was first observed by Lamb and Retherford \cite{Scully1997}, \cite{Milonni94}. This frequency shift is obtained from equations of motion for the atomic coherence operators, namely  $d/dt<\sigma^-(t)>$ and $d/dt<\sigma^+(t)>$. Using Eq.\eqref{Heisenberg} we obtain for the lowering operator \cite{Eberly1975,Milonni94}, 

 \fla{
\frac{d}{dt}<\sigma^-(t)>=-\left(\frac{\Gamma}{2}+i(\omega_0-\delta\omega)\right)<\sigma^-(t)>.
\label{Coherence-equation}
}
\noindent
with a similar expression for the raising operator $\sigma^{+}(t)=[\sigma^-(t)]^{*}$. Equation \eqref{Coherence-equation} indicates a decay in the atomic coherence at half the decay rate ($\frac{\Gamma}{2}$) and experiences a level shift ($-\delta\omega$) in the transition frequency $\omega_0$ given as  

\fla{
\delta\omega=\sum_{k\lambda} |g_{k\lambda}|^2 P\left(\frac{1}{\omega-\omega_0}-\frac{1}{\omega+\omega_0}\right)
\label{Lamb shift-equation}}
\noindent
where P refers to Cauchy principal value.

We remark here that because of our choice to work with normal ordering of field operators, the zero order vacuum part of the field that appears in Eq.\eqref{a-equation} does not contribute to the decay rate and shift since in normal ordering $<\hat{E}_F>=<\hat{a}>=0$, and only the source field term given by the second term in this equation contributes to the  decay rate and level shifts \cite{Milonni94}.  

 Inserting the expression for the SP quantized field amplitude Eq.\eqref{quantized-field} and coupling Eq.\eqref{coupling} into Eq.\eqref{Fermi-rule} for the decay rate subject to the conditions \eqref{sp-dispersion} for GSP to exist, we obtain the following expression for the SP decay rate

\fla{
\Gamma_H=\Gamma_0+\Gamma_{sp} , \Gamma_{sp}=\Gamma_{||}+\Gamma_z , 
\nonumber \\
\Gamma_{||}=\frac{3\pi c^2 \Gamma_0}{\omega_0}\frac{\sin^2(\theta_d)}{2} \times
\nonumber
\\
\left( \frac{\text{Re}[n_p]}{L_p} \frac{e^{-2\beta_1^p z}}{v_p}+\frac{\text{R}e[n_s]}{L_s}\frac{e^{-2\beta_1^s z}}{v_s} \right),
\nonumber \\
\Gamma_{z}=\frac{3\pi c^2 \Gamma_0}{\omega_0} \cos^2(\theta_d)   \left|\frac{k_{||}^p}{\beta_1^p}\right|^2 \frac{\text{R}e[n_p]}{L_p}\frac{e^{-2\beta_1^p z}}{v_p}.
\nonumber
\\
\label{vacuum decay}
}
\noindent
The SP group velocity $v_{(s,p)}=|\partial\omega/\partial k_{||}|$ is calculated from dispersion relation \eqref{sp-dispersion},\eqref{indices} and  $L_{s,p}$  
is the normalization length given in Eq.\eqref{Normalization}, and $n_{p,s}$ is given in Eq.\eqref{indices}.
The dipole emitter is located at distance z above the interface with magnitude $d=(d_{||}^2+d_z^2)^{1/2}$ and $d_{||}$ and $d_z$ are the parallel and normal to interface components.

Similarly we obtain for the transition frequency $\omega_0$ with dipole located in the upper medium $z>0$, the Lamb shift

\fla{
\delta\omega_H=\int \frac{\omega^2 d\omega}{\omega_0^3} P \left(\frac{1}{\omega-\omega_0}-\frac{1}{\omega+\omega_0}\right) \times 
\nonumber\\
\frac{3}{2} \Gamma_0 c^2 [\frac{\sin^2\theta_d}{2} \left(\frac{\text{Re}[n_p] e^{-2\beta_1^p z}}{ v_p L_p}+\frac{\text{Re}[n_s] e^{-2\beta_1^s z}} {v_s L_s} \right)
\nonumber\\
+\cos^2\theta_d \left|\frac{k_{||}^p}{\beta_1^p}\right|^2 \frac{\text{Re}[n_p] e^{-2\beta_1^p z}}{ v_p L_p}]. 
\label{HG Lambshift1}
}

This expression gives the difference in level shifts for the excited and ground states, and the index H in the above equations is to stress the Heisenberg equation description. 
The SP decay rate and Lamb shift are given in terms of free space decay rate $\Gamma_0=\frac{d^2 \omega_0^3}{3\pi\varepsilon_0\hbar c^3}$, which is constant and for atomic transition frequency $\omega_0$ in the visible region of spectrum has the value of the order  $\Gamma_0\approx10^8s^{-1}$ \cite{Loudon2003}. The total decay rate is the free space part ($\Gamma_0$), and the contribution due to SP modes ($\Gamma_{sp}$) ; $\Gamma=\Gamma_0+\Gamma_{sp}$, which is a function of atomic position z, transition frequency $\omega_0$, SP dispersions, graphene sheet etc.

\section{Green's function approach}
In the Green's function approach the dipole emitter  spontaneous emission rate is induced by a source field in the form of noise current or polarization term in the wave equation, and the Green's function satisfies the wave equation with delta function source term. 
For a dipole positioned in space with dielectric function $\varepsilon$ and permittivity $\mu$, the wave number $k=\omega/c \sqrt{\varepsilon\mu}$, and the electric field at point $r=(x,y,z)$ due to the dipole $\textbf{d}$ at $r_0=(x_0,y_0,z_0)$ is related to the dyadic Green's function in the form
\fla{\textbf{E}(r,\omega)=\omega^2 \mu_0 \mu [\overleftrightarrow{G}(r,r_0,\omega).\textbf{d}(r_0)].
\label{E-Green function}
}

\noindent
The electric field operator correlations are given in terms of imaginary part of dyadic Greens function through fluctuation dissipation theorem \cite{Welsch96,Dung1998,Matloob1995}. In this formalism the radiative decay rate at the transition frequency $\omega_0$ takes the form   \cite{Novotny2012,Goncalves2016,Fleischhauer2011} 

\fla{ 
\Gamma_G=\frac{2 \omega_0^2}{\hbar \varepsilon_0 c^2} [\textbf{d}^{*}.\text{Im}\overleftrightarrow{G}(r_0,r_0,\omega_0).\textbf{d}],
\label{GF-decayrate1}
}
\noindent
and the transition frequency Lamb shift $\delta\omega$ is 
\fla{ 
\delta\omega_G=\frac{1}{\hbar \pi \varepsilon_0 } \int_0^{\infty} d\omega \frac{\omega^2}{c^2} [\textbf{d}^{*}.\text{Im}\overleftrightarrow{G}(r_0,r_0,\omega_0).\textbf{d}]
\nonumber
\\
\times  P\left(\frac{1}{\omega-\omega_0}-
\frac{1}{\omega+\omega_0}\right)
\label{GF Lambshift1}.
}
and the index G indicates Greens function approach. The dyadic Green's function tensor $\overleftrightarrow{G}(r,r_0,\omega)$ is 
\fla{\overleftrightarrow{G}(r,r_0,\omega)=\left[\overleftrightarrow{I}+\frac{\nabla \nabla}{k^2}\right] {G_0}(r,r_0,\omega),
\label{Dyadic-Green function}
}
\noindent
where $\overleftrightarrow{I}$ is the unit dyad and the scalar function $G_0(r,r_0,\omega)=\exp{i k.R}/(4 \pi |R|)$ , $R=r-r_0$, which is itself a solution to the homogeneous electric field wave equation. 
Writing this scalar function in the Weyl expansion \cite{Novotny2012} and substituting into  Eq.\eqref{Dyadic-Green function} we obtain the two dimensional integral 

\fla{\overleftrightarrow{G}(r,r_0,\omega)=\frac{i}{8 \pi^2}\int \frac{d^2k_{||}}{k_{z}} \left[\overleftrightarrow{I}-\hat{k}\hat{k}\right] 
\nonumber
\\
\times{e^{i[(k_x (x-x_0)+k_y (y-y_0) +k_{z} (z+z_0)]}},
\label{Weyl form Green function}
}
\noindent
where the unit vector $\hat{k}=\textbf{k}/k$, $k_z=\sqrt{\omega^2\varepsilon/c^2-k_{||}^2}$ for non-magnetic media.
The expression in Eq.\eqref{Weyl form Green function} gives the dyadic Green functions in mixed form for both transverse electric (TE) and transverse magnetic (TM) polarized fields. To separate the TE and TM contributions to the dyadic Green functions we define the  
TE and TM unit vector polarizations $\hat{e}$ and  $\hat{h}$ respectively as 
\fla{\hat{e}=\frac{\textbf{k}\times\hat{z}}{|\textbf{k}\times\hat{z}|}  ,  \hat{h}=\hat{e}\times\hat{z} , \hat{k}=\textbf{k}/k, }
such that 
\fla{
\hat{e}\hat{e}+\hat{h}\hat{h}+\hat{k}\hat{k}=\overleftrightarrow{I}. 
\label{unit vectors}
}
We shall be interested in the case where the emitting dipole is located in the upper medium $(z>0)$, then the Green's function appropriate for this case $\overleftrightarrow{G}(r,r_0,\omega)$ must incorporate the Fresnel reflection coefficients for both TE and TM case. Thus inserting Eq.\eqref{unit vectors} into Eq.\eqref{Weyl form Green function} and incorporating the reflection coefficients $r^s,r^p$ we obtain the scattered dyadic Green's function for the dipole in the upper medium in the form 

\fla{\overleftrightarrow{G}_{sc}(r,r_0,\omega)=\frac{i}{8 \pi^2}\int d^2k_{||} \left[r^s \overleftrightarrow{M}_s+r^p \overleftrightarrow{M}_p\right] 
\nonumber
\\
\times{e^{i[(k_x (x-x_0)+k_y (y-y_0) +k_{z1} (z+z_0)]}},
\label{ref Green function}
}
\noindent
where the tensors $\overleftrightarrow{M}_{s,p}$ are the TE and TM contributions which were projected by the quantities $ \hat{e}\hat{e}$ and $\hat{h}\hat{h}$. The total Green's function is the free part that contributes to free space radiative decay and Lamb shift and the scattered part which is the graphene interface contribution; 
$\overleftrightarrow{G}=\overleftrightarrow{G}_0+\overleftrightarrow{G}_{sc}$. Using this expression for the Green's function into the decay rate Eq.\eqref{GF-decayrate1} leads to the following expression for the source field induced spontaneous emission \cite{Novotny2012,Goncalves2016}

\fla{
\Gamma_G={\Gamma_0}+\frac{3}{4}{\Gamma_0}\text{sin}^2\theta_d 
\nonumber
\\
\text{Re} \int_{0}^{\infty} u du \frac{r^s-r^p(1-u^2)}{\sqrt{1-u^2}} 
e^{2i k_{1} \sqrt{1-u^2} z_{0}} 
\nonumber
\\
+\frac{3}{2}{\Gamma_0}\text{cos}^2\theta_d   \text{Re} \int_{0}^{\infty} u^3 du \frac{r^p}{\sqrt{1-u^2}} 
e^{2i k_{1} \sqrt{1-u^2} z_{0}} 
\label{GF-decayrate}
}

\noindent
where $u=k_{||}/k_1$, $k_1=\sqrt{k_{||}^2+k_{z1}^2}=\omega\sqrt{\varepsilon_1}/c$, and $\theta_d$ is the dipole orientation angle with z-axis, where for $\theta_d=0$ the dipole is normal to interface while for $\theta_d=\pi/2$ the dipole is parallel to interface. The Fresnel reflection and transmission coefficients are given by Eqs.\eqref{Fresnel Reflection} and\eqref{Fresnel Transmission}, and the graphene sheet conductivity $\sigma(\omega)$ is given by expression in Eq.\eqref{conductivity}. The first term in Eq.\eqref{GF-decayrate} gives the free space decay rate while the remaining terms are the graphene sheet contributions with integrations are evaluated numerically. 

Eq.\eqref{vacuum decay} gives the dipole emitter decay rate derived from Heisenberg equation while Eq.\eqref{GF-decayrate} is the Green's function description decay rate. Similarly the transition frequency Lamb shifts Eqs.\eqref{HG Lambshift1} and \eqref{GF Lambshift1} give respectively the Heisenberg equation description and Green's function approach. We discuss these two physical quantities separately in the following sections.

\begin{figure}
    \centering
    \subfloat {(a){\includegraphics[width=8cm]{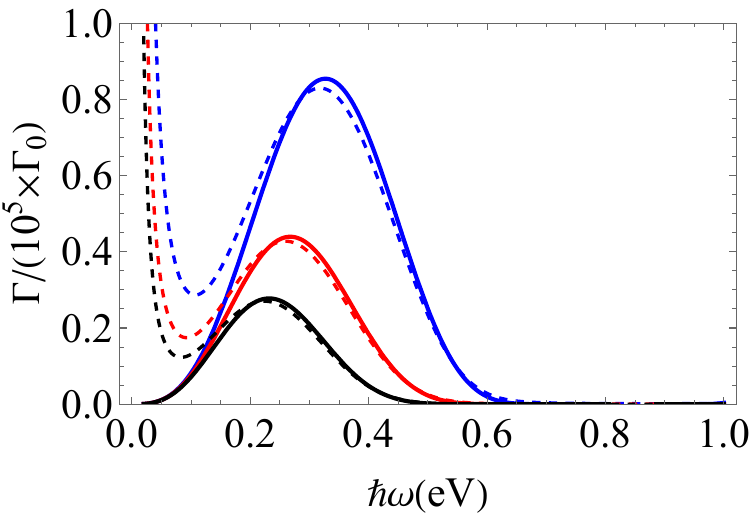}}}
    \qquad
    \subfloat{(b){\includegraphics[width=8cm]{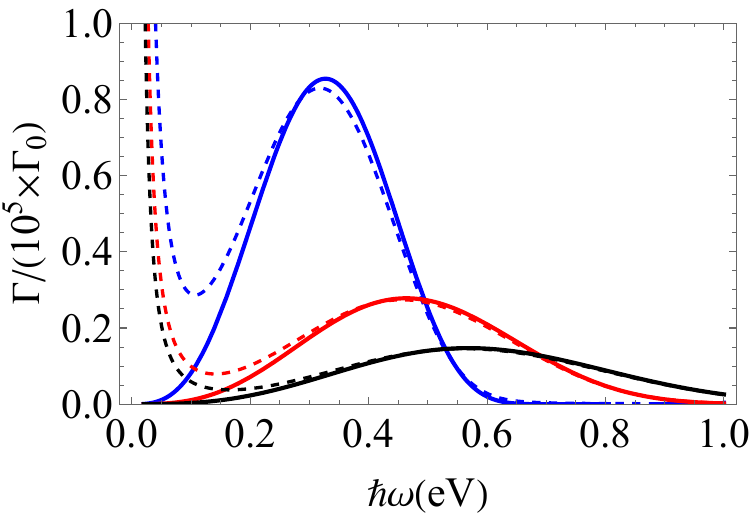}}}
    \qquad
    \subfloat{(c){\includegraphics[width=8cm]{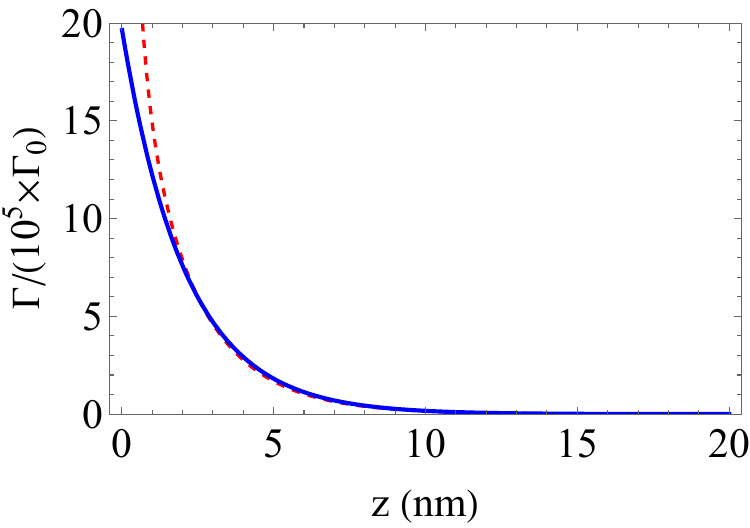}}}
    
    \caption{ The dipole emitter decay rates using (scheme-H) Eq.\eqref{vacuum decay} (solid blue lines) and (scheme-G) Eq.\eqref{GF-decayrate} (dashed red lines) as functions of dipole transition frequency $\hbar\omega_0$ and separation z. (a) Dipole emitter is placed above graphene sheet $10$ nm (upper blue lines), $15$ nm (mid red lines) and $20$ nm (lower black lines), for Fermi energy $E_F=0.5$ eV. (b) Dipole is fixed at $10$ nm above interface for different Fermi energies; $E_F=0.5$ eV (blue lines), $E_F=1$ eV (red lines), and $E_F=1.5$ eV (black lines). (c) Decay rates are shown as functions of emitter-graphene separation $z$ (nm) for Fermi energy $E_F=0.5$ eV. Other parameters are   
    $\varepsilon_1=\varepsilon_2=1$ and $\hbar\tau^{-1}=0.05$ eV.}
    \label{fig:comparedecayw}
\end{figure}

\subsection{Graphene SP Decay rate}
The radiative decay rates derived in scheme-H (Heisenberg equation description Eq.\eqref{vacuum decay} using phenomenologically quantized SP field), and scheme-G (the source field Dyadic Green's function approach Eq.\eqref{GF-decayrate}) are shown for comparison in Fig.\ref{fig:comparedecayw}a,b as functions of transition energy $\hbar\omega_0$(eV) for different  dipole locations $z>0$, and Fermi energy $E_F$, while Fig.\eqref{fig:comparedecayw}c shows decay rates as functions of dipole emitter locations $z$. The two descriptions show excellent agreement in the frequency range where the phenomenological quantization of SP is valid. This range of validity is controlled by the Fermi energy and the electron scattering rate. For the scattering rate $\hbar\tau^{-1}=0.05$ eV and Fermi energy $E_F=0.5$ eV, this range spans the frequency 0.2-0.8 eV. In this frequency range there is an excellent agreement between the two methods as in Figs.\eqref{fig:comparedecayw}. The agreement even gets better with smaller values for the electron scattering rate. For frequencies below 0.2 eV, there is a large discrepancy, which is attributed to two reasons; first, in this frequency range SP losses are high (see Fig.2) and the phenomenological quantization of SP field is not very good  approximation as stated before. Second, the decay rates derived from Green's function contain contributions from all types of modes (radiation, guided and evanescent modes), whereas the decay rates calculated from quantization procedure and Heisenberg equation give only the SP contribution to the decay rates. The analysis here agrees with other calculations where similar behavior have been observed \cite{Goncalves2016,Ferreira2020}.        

The decay rate decreases exponentially with increasing distance from interface due to high field confinement, whereas it decreases as Fermi energy is increased. The decay rate attains a high peak at some transition frequency corresponding to SP resonance \cite{Goncalves2016} and suffers a dip near Fermi energy. This behavior of the decay rate can be seen with reference to wavenumber $k_{||}$ that we discussed before. The peaks are reduced and red-shifted to lower frequency as the emitter recedes away from interface. They are reduced and broadened but blue shifted to higher frequency as Fermi energy increases. The ratio  $P_F=\Gamma_{sp}/\Gamma_0$ is the Purcell factor and gives the enhancement of spontaneous decay rate due to SP modes interacting with the dipole emitter near the graphene sheet and defines the enhancement factor. The SP decay rate is enhanced by 5-6 orders of magnitudes compared to free space decay rate $\Gamma_0$. 
This behavior of the decay rate and the large enhancement obtained here agree well with other works \cite{Koppens2011,Ferreira2020} and the two methods of calculations  also agree here. 

The decay rates $\Gamma_{H,G}$ show interesting dependence on the emitter-graphene separation z at short distances. We observe from Figs.\eqref{fig:comparedecayw}c that in the Heisenberg description (blue solid lines) the decay rates decrease slower than the Greens function case (red dashed lines). Inspection of Equations for the decay rates at very short distances in both schemes show that the rates $\Gamma_{H}$ decay exponentially with distance, while the rates 
$\Gamma_{G}$ decrease as power $\frac{1}{z^3}$. This can be seen from the fact that at short distances z, the dominant contributions come from the large TM wave number components as noted in Fig.\eqref{fig:dispersion} where we saw that TM modes wave number is 2-3 order of magnitudes larger than TE case. Then evaluation of the Greens function integral in the decay rates in these limits shows that the rates $\Gamma_{G}$ exhibit $\frac{1}{z^3}$ dependence at short distances z, and this explains the stated slower/faster decay rates $\Gamma_{H,G}$. This exponential vs power dependence at short distances also explains why the decay rate $\Gamma_{H}$ is finite, while the rate $\Gamma_{G}$ diverges at very small distances since it includes large $k_{||}$ modes that are lossy. 


So, the descriptions of spontaneous emission rates with phenomenological SP field quantization and Green's function approach are in excellent agreement as evident from numerical simulations in Fig.\ref{fig:comparedecayw}. 

The radiative decay rates depend on many other factors namely location of the emitter near graphene sheet, the Fermi energy, and dipole orientations etc. Such rich parameters provide more options to control decay rates and graphene-emitter dynamics.

\subsection{Graphene SP Lamb shift}

The graphene induced transition frequency Lamb shifts are given in the Heisenberg description  Eq.\eqref{HG Lambshift1} or Greens function approach Eq.\eqref{GF Lambshift1}, and the divergent free part Lamb shifts are assumed to have been absorbed in the definition of transition frequency $\omega_0$. The Lamb shifts mathematical expressions however experience poles along real axis at $\omega=\omega_0$ and contain the Cauchy principal part which is not convenient for numerical calculations due to highly oscillatory behavior. To render both Lamb shift expressions useful for numerical calculations we follow authors \cite{Fleischhauer2011,Eriksen2025,Verlekar2025} and perform Wick rotation from real to imaginary axis $\omega\rightarrow{i\omega}$. Then Eq.\eqref{HG Lambshift1} becomes 

\fla{
\delta\omega_H=- \frac{ \omega_0^2 d^2}{\varepsilon_0 \hbar c^2} K(\omega_0) - \frac{2 \omega_0 d^2}{\pi \varepsilon_0 \hbar c^2} \int_0^{\infty} \frac{\omega^2 d\omega}{\omega^2+\omega_0^2} K(i\omega),
\nonumber\\
 K(x)=\left(\frac{1}{2} \sin^2\theta_d+\cos^2\theta_d \left|\frac{k_{||}^p}{\beta_1^p}\right|^2 \right) \frac{\text{Im}[n_p(x)] e^{-2\beta_1^p z}}{ (v_p/c) (2L_p)} 
 \nonumber\\
 +\frac{1}{2} \sin^2\theta_d \frac{\text{Im}[n_s(x)] e^{-2\beta_1^s z}} {(v_s/c) (2L_s)} 
\nonumber\\
\label{HG Lamb shift2}
}

This equation is the transition frequency Lamb shift in the Heisenberg equation description due to graphene sheet surface plasmon polaritons. The Kernel $K(x)$ is a function of $x=\omega_0$ or $i\omega$, and the quantities $n_{(s,p)}$, $v_{(s,p)}$, $L_{(s,p)}$, $k_{||}$, and $\beta$ are all functions of $x$. 

The corresponding Lamb shift in Green's function approach is obtained in a similar fashion from Eq. \eqref{GF Lambshift1} and gives 
\fla{
\delta\omega_G=\frac{\omega_0^2 d^2}{\varepsilon_0 \hbar c^2}
\text{R}e[\hat{d}.\overleftrightarrow{G}_{sc}(r_0,r_0,\omega_0).\hat{d}]
\nonumber
\\
+\frac{2\omega_0 d^2}{\pi \varepsilon_0 \hbar c^2} \int_0^{\infty} \frac{\omega^2 d\omega}{\omega^2+
\omega_0^2} \text{R}e[\hat{d}.\overleftrightarrow{G}_{sc}(r_0,r_0,i\omega).\hat{d}].
\label{GF Lamb shift2}
}
 The above Eq.\eqref{HG Lamb shift2} describes contribution of graphene SP modes only, while Eq. \eqref{GF Lamb shift2} includes contributions from propagating waves and evanescent surface modes. The frequency dependent Greens function is given by expression in Eq.\eqref{ref Green function}.

\begin{figure}
    \centering
    {(a)\includegraphics[width=8cm]{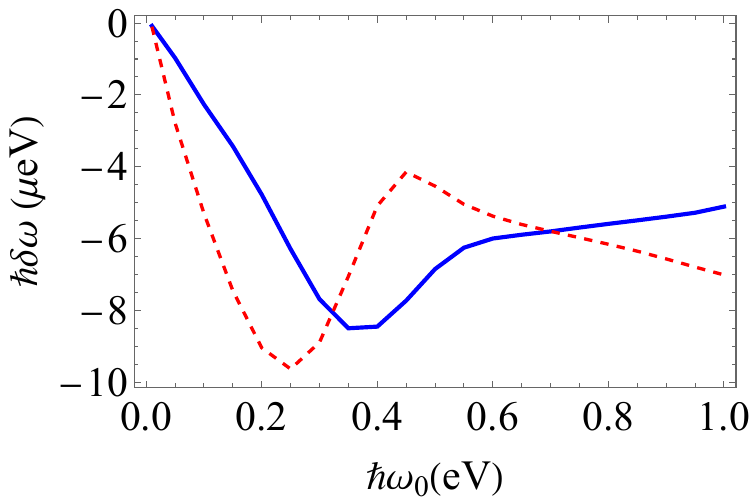}}
    \subfloat{(b){\includegraphics[width=8cm]{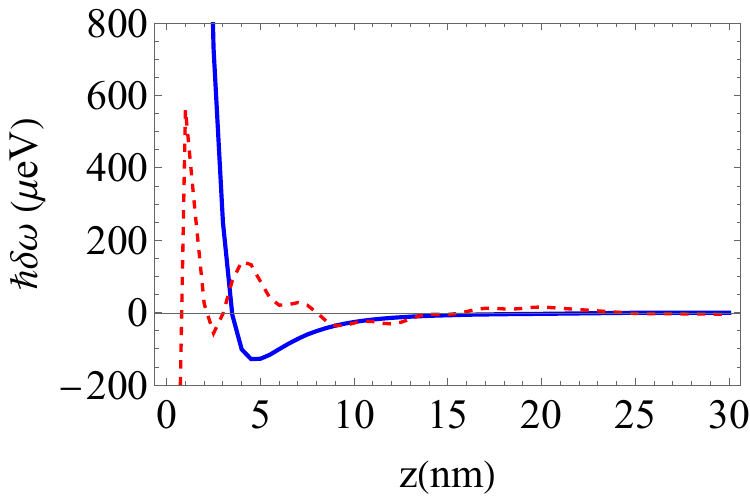}}}
    \caption{ (a) The Lamb shifts $\delta\omega_H$ in Eq.\eqref{HG Lamb shift2} (blue solid line) and $\delta\omega_G$ in Eq.\eqref{GF Lamb shift2} (red dashed line) as functions of the dipole transition energy $\hbar\omega_0$ for emitter-graphene separation $15$ nm above interface. (b) Lamb shifts as functions of emitter-graphene separation z (nm) for dipole transition energy  $\hbar\omega_0=0.5$ (eV).  Other parameters are Fermi energy $E_F=0.5$ eV, dipole orientation angle $\theta_d=0$, electron scattering rate $\hbar\tau^{-1}=0.05$ eV and $\varepsilon_1=\varepsilon_2=1$.}
    \label{fig:HG-LambShift}
\end{figure}

 
 The Lamb shift expressions Eqs.\eqref{HG Lamb shift2} and \eqref{GF Lamb shift2} diverge for large $\omega$. To facilitate the numerical analysis we introduce a cut off $\omega_{max}$ to regulate the Lamb shift integrals. Since the maximum frequency range of interest is about $\hbar\omega\approx0.80$ eV (the frequency range for the validity of SP phenomelogical quamtization and low loss approximation), we take the cut off to be two order of magnitudes larger i.e. $\hbar\omega_{max}\approx80$ eV which is much larger than the frequency range of interest. The Lamb shifts are calculated numerically and shown for comparison in Figs.\eqref{fig:HG-LambShift} as functions of dipole transition frequency (a), and as functions of emitter-graphene sheet separation z (nm) in Fig(b).

 In (a) the Lamb shifts in both schemes produce the same correct order of magnitude results in agreement with other calculations \cite{Liao2024,Eriksen2025,Verlekar2025,Chang2017,Eriksen2022}. They show similar behavior and shape with $\lesssim10\%$ deviations. The Lamb shifts in both schemes start from zero at very low transition frequency and decrease to negative values in the range of few $\mu$ eV, passing through a valley near $\hbar\omega_0=0.2-0.4$ eV and attaining peaks near $\hbar\omega_0=0.5$ eV. 
 The depths of the two dips and the height of the two peaks deviate by a factor of order $\approx10\%$ that is within the acceptable discrepancy range. The locations of the dips and peaks are slightly shifted. This discrepancy can be again attributed to inherent losses in the phenomenological quantization in scheme-H and to the contribution of all other radiative and surface modes in scheme-G.   
The behavior of Lamb shifts with emitter-graphene separation is shown in Fig.\eqref{fig:HG-LambShift}b. At intermediate and large separations $z\gtrsim9$ nm the agreement is good within discrepancy $\approx10\%$. Very close to graphene sheet $z<9$ nm, the Lamb shift $\delta\omega_H$ shows a dip near z=5 nm and then diverges due to large $k_{||}$ lossy modes. The dip results from the interference of the two terms in \eqref{HG Lamb shift2}.  The Green's function Lamb shift $\delta\omega_G$ shows pronounced oscillatory behavior and decays faster than the $\delta\omega_H$. The discrepancy of Lamb shifts in Fig.\eqref{fig:HG-LambShift}b at extremely short distances is attributed to the behavior of the exponential factors appearing in the Green's functions integrals. In the Lamb shift $\delta\omega_H$ the exponential factors are pure real and whence decay with increasing distance since it describes only SP modes contribution. The Lamb shift $\delta\omega_G$ on the other hand incorporates all types of modes (radiative, guided, surface modes...), and the exponential factors are complex which leads to the oscillatory behavior very close to interface. In fact detailed analysis show that at extremely short distances from interface the Lamb shift $\delta\omega_G$ has the asymptotic form $\frac{\text{cos}(\alpha z)}{z^3}e^{-\beta z}$. This approximate expression combines oscillatory, exponential and power decay which very well describes the behavior shown in the Lamb shift at very short distances. The lamb shift $\delta\omega_G$ diverges as $1/z^3$, this is because it includes all modes. This divergence of Lamb shift at very short distances can be rectified by modifying the graphene conductivity to include nonlocal effects which are present in the large $k_{||}$ limit $\sigma(\omega,k_{||})$ and using the appropriate expression that takes into account the k dependence of conductivity. Due to space limitation we do not discuss this here \cite{Goncalves2016}.


\section{Conclusion}
 We investigated the correspondence between the Heisenberg equation's description with phenomenological field quantization and the dyadic Green's function approach to radiative decay rate and Lamb shift. Our numerical simulations show that the two methods are in excellent agreement in the calculations of the decay rates in the frequency range where the SP phenomenological field quantization is valid. On the other hand, calculations of Lamb shifts show good agreement where both methods produce the same correct order of magnitude within $10\%$ discrepancy. The discrepancies arise due to inherent attenuation in the SP field and to the fact that the Green's functions integral incorporates all types of modes, whereas the phenomenological field quantization applies here to the SP modes only. We have explored the behavior of radiative decay rate and Lamb shift in the two schemes at very short distances from interface. The analysis reveals that in the Heisenberg equation description the radiative decay rate decreases exponentially with distance z from graphene sheet interface, while in the Green's function approach it shows $\frac{1}{z^3}$ dependence on distance z from interface. The analysis of Lamb shift at extremely short separations show exponential decay in the scheme-H, while in the scheme-G it shows combined oscillatory and exponential decay with distance z. 
 
 We believe this work is of interest to the community working in graphene QED aspects. The dyadic Green's function approach is known to be robust and takes into account the material dispersion and attenuation. However it is known to involve heavy analytical calculations and require large computational resources and time. The Heisenberg equation description with phenomenological field quantization relies on the assumption of low attenuation approximation, and has the advantage of less demanding numerical simulation.
 This comparative analytical and numerical analysis may shed light on the usefulness and limitations of both approaches offering flexibility to use the more convenient approach.

\bibliography{main}

\end{document}